\def\paperstyle{arxiv}
\def\paperedition{journal}
\def\bluechanges{0}
\def\linenumbersbuild{0}
\def\showdraftbuild{0}
\def\anonymousbuild{0}
\def\finalbuild{1}
\providecommand{\paperstyle}{arxiv}
\providecommand{\bluechanges}{1}
\providecommand{\showdraftbuild}{0}
\providecommand{\anonymousbuild}{0}
\providecommand{\finalbuild}{0}
\ifnum\finalbuild=1\relax
  \def\bluechanges{0}
  \def\showdraftbuild{0}
\fi
\makeatletter
\def\input@path{{styles/lipics/}{styles/lncs/}{styles/siam/}{styles/arxiv/}}
\makeatother
\RequirePackage{etoolbox}
\ifnum\finalbuild=1\relax
  \ifdefstring{\paperstyle}{lipics}{}{\def\linenumbersbuild{0}}
\fi

\ifdefstring{\paperstyle}{arxiv}
  {\providecommand{\paperedition}{journal}}
  {\providecommand{\paperedition}{conference}}
\ifdefstring{\paperstyle}{lipics}
  {\providecommand{\linenumbersbuild}{1}}
  {\providecommand{\linenumbersbuild}{0}}
\PassOptionsToPackage{ruled}{algorithm}
\ifdefstring{\paperstyle}{lipics}{\documentclass[a4paper,UKenglish,cleveref,autoref,thm-restate]{lipics-v2021}}{%
  \ifdefstring{\paperstyle}{lncs}{\documentclass[runningheads,envcountsame]{llncs}}{%
    \ifdefstring{\paperstyle}{siam}{\documentclass[twoside,leqno]{article}}{%
      \ifdefstring{\paperstyle}{arxiv}{\documentclass[11pt,letterpaper]{article}}{%
        \errmessage{Unknown paperstyle: choose arxiv, lipics, lncs, or siam}}}}}

\usepackage{float}
\usepackage[Tol,keep-defaults,no-tikz]{colorblind}
\colorlet{newdefcolor}{T-Q-V3}

\usepackage{styles/arxiv/custom-arxiv}
\usepackage{orcidlink}
\theoremstyle{definition}
\arxivsharedtheorem{exercise}{Exercise}
\arxivsharedtheorem{solution}{Solution}
\arxivsharedtheorem{property}{Property}
\theoremstyle{remark}
\arxivsharedtheorem{note}{Note}

\NewDocumentCommand{\email}{m}{{\sffamily\color{black}#1}}

\usepackage{multirow}
\usepackage{dsfont}
\usepackage{mathrsfs}
\usepackage{mathtools}
\usepackage{url}
\usepackage{xspace}
\usepackage[most]{tcolorbox}
\usepackage{microtype}
\usepackage{graphicx}
\usepackage{xcolor}
\usepackage{booktabs}
\usepackage{tabularx}
\usepackage{tikz}
\usepackage{standalone}
\usepackage[ruled]{algorithm}
\usepackage{algpseudocode}
\ifnum\finalbuild=1\relax
  \usepackage[disable]{todonotes}
\else
  \usepackage[textsize=small]{todonotes}
\fi
\usepackage{thmtools}
\usepackage{thm-restate}
\usepackage{placeins}
\usepackage{changepage}
\usepackage{doi}

\newcommand{\tg}{\cG}

\newcommand{\Texp}[2][]{%
  \ensuremath{T_{\mathrm{EXP}}\ifstrempty{#1}{}{^{(#1)}}%
    \ifstrempty{#2}{}{(#2)}}%
}

\newcommand{\PaperStatementReference}[3]{%
  \crefname{#1}{#2}{#3}%
  \Crefname{#1}{#2}{#3}%
  \ifdefstring{\paperstyle}{arxiv}{}{%
    \AtBeginEnvironment{#1}{\crefalias{theorem}{#1}}%
  }%
}
\PaperStatementReference{theorem}{Theorem}{Theorems}
\PaperStatementReference{definition}{Definition}{Definitions}
\PaperStatementReference{lemma}{Lemma}{Lemmas}
\PaperStatementReference{corollary}{Corollary}{Corollaries}
\PaperStatementReference{proposition}{Proposition}{Propositions}
\PaperStatementReference{claim}{Claim}{Claims}
\PaperStatementReference{observation}{Observation}{Observations}
\PaperStatementReference{remark}{Remark}{Remarks}
\PaperStatementReference{example}{Example}{Examples}
\PaperStatementReference{conjecture}{Conjecture}{Conjectures}
\PaperStatementReference{exercise}{Exercise}{Exercises}
\PaperStatementReference{note}{Note}{Notes}
\PaperStatementReference{assumption}{Assumption}{Assumptions}
\PaperStatementReference{prop_def}{Proposition-Definition}{Proposition-Definitions}
\PaperStatementReference{problem}{Problem}{Problems}
\PaperStatementReference{algo}{Algorithm}{Algorithms}
\PaperStatementReference{solution}{Solution}{Solutions}
\PaperStatementReference{property}{Property}{Properties}
\PaperStatementReference{question}{Question}{Questions}

\AddToHook{cmd/appendix/after}{%
}

\Crefname{figure}{Figure}{Figures}
\Crefname{claim}{Claim}{Claims}
\Crefname{algorithm}{Algorithm}{Algorithms}

\newif\ifSHOWDRAFT
\SHOWDRAFTfalse
\ifnum\showdraftbuild=1\relax\SHOWDRAFTtrue\fi

\newcommand{\cG}{\ensuremath{\mathcal{G}}}

\newcommand{\bE}{\ensuremath{\mathbb{E}}}

\allowdisplaybreaks

\NewCommandCopy{\standardoperatorname}{\operatorname}
\RenewDocumentCommand{\operatorname}{s m}{%
  \IfBooleanTF{#1}
    {\standardoperatorname*{\mathsf{#2}}}
    {\standardoperatorname{\mathsf{#2}}}%
}

\ifdefstring{\paperstyle}{arxiv}{%
}{}
\providecommand{\email}[1]{\href{mailto:#1}{#1}}

\newif\ifjournaledition
\ifdefstring{\paperedition}{journal}{\journaleditiontrue}{%
  \ifdefstring{\paperedition}{conference}{\journaleditionfalse}{%
    \PackageError{paper-template}{Unknown edition: \paperedition}{Use journal or conference.}}}

\newcommand{\new}[1]{{\ifnum\bluechanges=1\relax\color{T-Q-V1}\fi#1}}
\ifnum\anonymousbuild=1\relax
  \ifdefstring{\paperstyle}{lipics}{%
    \renewcommand{\funding}[1]{}
    \renewcommand{\acknowledgements}[1]{}
    \renewcommand{\relatedversion}[1]{}
    \renewcommand{\supplement}[1]{}
  }{}
  \AddToHook{begindocument/end}{%
    \hypersetup{pdfauthor={},pdfsubject={}}%
  }
\fi

\title{Nearly Tight Bounds for Temporal Exploration}
\newcommand{\papershorttitle}{Nearly Tight Bounds for Temporal Exploration}
\newcommand{\paperkeywords}{temporal graphs, temporal exploration, network flows}
\date{}

\ifdefstring{\paperstyle}{lipics}{%
  \titlerunning{\papershorttitle}
  \keywords{\paperkeywords}
  \ccsdesc[500]{Theory of computation~Design and analysis of algorithms}
  \hideLIPIcs 
}{}
\ifdefstring{\paperstyle}{lncs}{\titlerunning{\papershorttitle}}{}

\ExplSyntaxOn
\seq_new:N \g__paper_authors_seq
\seq_new:N \g__paper_institutions_seq
\tl_new:N \g__paper_names_tl
\tl_new:N \g__paper_running_tl
\tl_new:N \g__paper_author_list_tl
\tl_new:N \g__paper_institute_list_tl
\tl_new:N \l__paper_name_tl
\tl_new:N \l__paper_running_tl
\clist_new:N \l__paper_affiliations_clist
\tl_new:N \l__paper_email_tl
\tl_new:N \l__paper_orcid_tl
\tl_new:N \l__paper_homepage_tl
\tl_new:N \l__paper_funding_tl
\tl_new:N \l__paper_details_tl
\tl_new:N \l__paper_ids_tl
\tl_new:N \l__paper_institution_tl
\tl_new:N \l__paper_emails_tl
\seq_new:N \l__paper_emails_seq
\bool_new:N \g__paper_rendered_bool
\msg_new:nnn {paper-authors}{required}{Each~author~needs~a~name~and~at~least~one~affiliation.}
\msg_new:nnn {paper-authors}{empty}{Declare~at~least~one~author~in~authors.tex.}
\msg_new:nnn {paper-authors}{rendered}{Declare~authors~before~rendering,~and~render~only~once.}
\keys_define:nn {paper/author}
  {
    name .tl_set:N = \l__paper_name_tl,
    running-name .tl_set:N = \l__paper_running_tl,
    running_name .meta:n = {running-name={#1}},
    affiliation .code:n = {\clist_set:Nn \l__paper_affiliations_clist {{#1}}},
    affiliations .clist_set:N = \l__paper_affiliations_clist,
    email .tl_set:N = \l__paper_email_tl,
    orcid .tl_set:N = \l__paper_orcid_tl,
    homepage .tl_set:N = \l__paper_homepage_tl,
    funding .tl_set:N = \l__paper_funding_tl,
  }
\NewDocumentCommand \PaperAuthor {m}
  {
    \bool_if:NT \g__paper_rendered_bool {\msg_error:nn {paper-authors}{rendered}}
    \group_begin:
    \tl_clear:N \l__paper_name_tl
    \tl_clear:N \l__paper_running_tl
    \clist_clear:N \l__paper_affiliations_clist
    \tl_clear:N \l__paper_email_tl
    \tl_clear:N \l__paper_orcid_tl
    \tl_clear:N \l__paper_homepage_tl
    \tl_clear:N \l__paper_funding_tl
    \keys_set:nn {paper/author}{#1}
    \bool_lazy_or:nnTF
      {\tl_if_blank_p:V \l__paper_name_tl}
      {\clist_if_empty_p:N \l__paper_affiliations_clist}
      {\msg_error:nn {paper-authors}{required}}
      {
        \seq_gput_right:Nx \g__paper_authors_seq
          {
            {\exp_not:V \l__paper_name_tl}
            {\exp_not:V \l__paper_running_tl}
            {\exp_not:V \l__paper_affiliations_clist}
            {\exp_not:V \l__paper_email_tl}
            {\exp_not:V \l__paper_orcid_tl}
            {\exp_not:V \l__paper_homepage_tl}
            {\exp_not:V \l__paper_funding_tl}
          }
        \tl_if_empty:NF \g__paper_names_tl
          {
            \tl_gput_right:Nn \g__paper_names_tl {,~}
            \tl_gput_right:Nn \g__paper_running_tl {,~}
          }
        \tl_gput_right:NV \g__paper_names_tl \l__paper_name_tl
        \tl_if_blank:VTF \l__paper_running_tl
          {\tl_gput_right:NV \g__paper_running_tl \l__paper_name_tl}
          {\tl_gput_right:NV \g__paper_running_tl \l__paper_running_tl}
        \clist_map_inline:Nn \l__paper_affiliations_clist
          {
            \seq_if_in:NnF \g__paper_institutions_seq {##1}
              {\seq_gput_right:Nn \g__paper_institutions_seq {##1}}
          }
      }
    \group_end:
  }
\cs_new_protected:Npn \__paper_detail:n #1
  {
    \tl_if_empty:NF \l__paper_details_tl {\tl_put_right:Nn \l__paper_details_tl {;~}}
    \tl_put_right:Nn \l__paper_details_tl {#1}
  }
\cs_new_protected:Npn \__paper_author_separator:
  {\tl_if_empty:NF \g__paper_author_list_tl {\tl_gput_right:Nn \g__paper_author_list_tl {~\and~}}}
\cs_new_protected:Npn \__paper_render_article:nnnnnnn #1#2#3#4#5#6#7
  {
    \tl_clear:N \l__paper_details_tl
    \clist_map_inline:nn {#3}{\__paper_detail:n {##1}}
    \tl_if_blank:nF {#4}{\__paper_detail:n {\email{#4}}}
    \tl_if_blank:nF {#6}{\__paper_detail:n {\url{#6}}}
    \tl_if_blank:nF {#7}{\__paper_detail:n {#7}}
    \__paper_author_separator:
    \tl_gput_right:Nn \g__paper_author_list_tl {#1}
    \tl_gput_right:Nx \g__paper_author_list_tl
      {\exp_not:N \thanks{\exp_not:V \l__paper_details_tl}}
  }
\int_new:N \l__paper_author_index_int
\cs_new_protected:Npn \__paper_arxiv_collect:nnnnnnn #1#2#3#4#5#6#7
  {
    \exp_args:NnV \clist_if_in:nnT {#3}\l__paper_institution_tl
      {
        \tl_if_empty:NF \l__paper_ids_tl
          {\tl_put_right:Nn \l__paper_ids_tl {,}}
        \tl_put_right:Nx \l__paper_ids_tl {\int_use:N \l__paper_author_index_int}
        \tl_if_blank:nF {#4}
          {
            \seq_if_in:NnF \l__paper_emails_seq {#4}
              {
                \seq_put_right:Nn \l__paper_emails_seq {#4}
                \tl_if_empty:NF \l__paper_emails_tl
                  {\tl_put_right:Nn \l__paper_emails_tl {,~}}
                \tl_put_right:Nn \l__paper_emails_tl {\email{#4}}
              }
          }
      }
  }
\cs_new_protected:Npn \__paper_arxiv_affiliations:
  {
    \seq_map_inline:Nn \g__paper_institutions_seq
      {
        \tl_set:Nn \l__paper_institution_tl {##1}
        \tl_clear:N \l__paper_ids_tl
        \tl_clear:N \l__paper_emails_tl
        \seq_clear:N \l__paper_emails_seq
        \seq_map_indexed_inline:Nn \g__paper_authors_seq
          {
            \int_set:Nn \l__paper_author_index_int {####1}
            \__paper_arxiv_collect:nnnnnnn ####2
          }
        \tl_set:Nn \l__paper_details_tl {##1.}
        \tl_if_empty:NF \l__paper_emails_tl
          {
            \tl_put_right:Nn \l__paper_details_tl {~Email}
            \int_compare:nNnT {\seq_count:N \l__paper_emails_seq} > {1}
              {\tl_put_right:Nn \l__paper_details_tl {s}}
            \tl_put_right:Nx \l__paper_details_tl
              {:~\exp_not:V \l__paper_emails_tl .}
          }
        \use:x
          {
            \exp_not:N \affil [\exp_not:V \l__paper_ids_tl]
              {\exp_not:V \l__paper_details_tl}
          }
      }
  }
\cs_new_protected:Npn \__paper_render_arxiv:nnnnnnn #1#2#3#4#5#6#7
  {
    \int_incr:N \l__paper_author_index_int
    \tl_clear:N \l__paper_details_tl
    \tl_if_blank:nF {#6}{\__paper_detail:n {\url{#6}}}
    \tl_if_blank:nF {#7}{\__paper_detail:n {#7}}
    \tl_set:Nn \l__paper_name_tl {#1}
    \tl_if_blank:nF {#5}{\tl_put_right:Nn \l__paper_name_tl {\,\orcidlink{#5}}}
    \tl_if_empty:NF \l__paper_details_tl
      {
        \tl_put_right:Nx \l__paper_name_tl
          {\exp_not:N \thanks{\exp_not:V \l__paper_details_tl}}
      }
    \use:x
      {
        \exp_not:N \author [\int_use:N \l__paper_author_index_int]
          {\exp_not:V \l__paper_name_tl}
      }
  }
\cs_new_protected:Npn \__paper_render_lipics:nnnnnnn #1#2#3#4#5#6#7
  {
    \tl_clear:N \l__paper_details_tl
    \clist_map_inline:nn {#3}
      {
        \tl_if_empty:NF \l__paper_details_tl {\tl_put_right:Nn \l__paper_details_tl {~\and~}}
        \tl_put_right:Nn \l__paper_details_tl {##1}
      }
    \tl_if_blank:nF {#6}{\tl_put_right:Nn \l__paper_details_tl {~\and~\url{#6}}}
    \use:x
      {
        \exp_not:N \author {\exp_not:n {#1}}{\exp_not:V \l__paper_details_tl}
          {\exp_not:n {#4}}{\exp_not:n {#5}}{\exp_not:n {#7}}
      }
  }
\cs_new_protected:Npn \__paper_render_lncs:nnnnnnn #1#2#3#4#5#6#7
  {
    \tl_clear:N \l__paper_ids_tl
    \seq_map_indexed_inline:Nn \g__paper_institutions_seq
      {
        \clist_if_in:nnT {#3}{##2}
          {
            \tl_if_empty:NF \l__paper_ids_tl {\tl_put_right:Nn \l__paper_ids_tl {,}}
            \tl_put_right:Nn \l__paper_ids_tl {##1}
          }
      }
    \__paper_author_separator:
    \tl_gput_right:Nx \g__paper_author_list_tl
      {\exp_not:n {#1\inst}{\exp_not:V \l__paper_ids_tl}}
    \tl_clear:N \l__paper_details_tl
    \tl_if_blank:nF {#7}{\__paper_detail:n {#7}}
    \tl_if_blank:nF {#6}{\__paper_detail:n {\url{#6}}}
    \tl_if_empty:NF \l__paper_details_tl
      {\tl_gput_right:Nx \g__paper_author_list_tl {\exp_not:N \thanks{\exp_not:V \l__paper_details_tl}}}
  }
\cs_new_protected:Npn \__paper_collect_email:nnnnnnn #1#2#3#4#5#6#7
  {
    \exp_args:NnV \clist_if_in:nnT {#3}\l__paper_institution_tl
      {
        \tl_if_blank:nF {#4}
          {
            \seq_if_in:NnF \l__paper_emails_seq {#4}
              {
                \seq_put_right:Nn \l__paper_emails_seq {#4}
                \tl_if_empty:NF \l__paper_emails_tl {\tl_put_right:Nn \l__paper_emails_tl {,~}}
                \tl_put_right:Nn \l__paper_emails_tl {#4}
              }
          }
      }
  }
\cs_new_protected:Npn \__paper_lncs_institutes:
  {
    \seq_map_inline:Nn \g__paper_institutions_seq
      {
        \tl_set:Nn \l__paper_institution_tl {##1}
        \tl_clear:N \l__paper_emails_tl
        \seq_clear:N \l__paper_emails_seq
        \seq_map_inline:Nn \g__paper_authors_seq {\__paper_collect_email:nnnnnnn ####1}
        \tl_if_empty:NF \g__paper_institute_list_tl
          {\tl_gput_right:Nn \g__paper_institute_list_tl {~\and~}}
        \tl_gput_right:Nn \g__paper_institute_list_tl {##1}
        \tl_if_empty:NF \l__paper_emails_tl
          {\tl_gput_right:Nx \g__paper_institute_list_tl {\exp_not:n {\\\email}{\exp_not:V \l__paper_emails_tl}}}
      }
    \exp_args:NV \institute \g__paper_institute_list_tl
  }
\NewDocumentCommand \RenderPaperAuthors {}
  {
    \bool_if:NT \g__paper_rendered_bool {\msg_error:nn {paper-authors}{rendered}}
    \seq_if_empty:NT \g__paper_authors_seq {\msg_error:nn {paper-authors}{empty}}
    \bool_gset_true:N \g__paper_rendered_bool
    \str_case:Vn \paperstyle
      {
        {arxiv}{\cs_set_eq:NN \__paper_render_author:nnnnnnn \__paper_render_arxiv:nnnnnnn}
        {siam}{\cs_set_eq:NN \__paper_render_author:nnnnnnn \__paper_render_article:nnnnnnn}
        {lncs}{\cs_set_eq:NN \__paper_render_author:nnnnnnn \__paper_render_lncs:nnnnnnn}
        {lipics}{\cs_set_eq:NN \__paper_render_author:nnnnnnn \__paper_render_lipics:nnnnnnn}
      }
    \seq_map_inline:Nn \g__paper_authors_seq {\__paper_render_author:nnnnnnn ##1}
    \str_case:VnF \paperstyle
      {
        {lipics}{
          \exp_args:NV \authorrunning \g__paper_running_tl
          \exp_args:NV \Copyright \g__paper_names_tl
        }
        {arxiv}{\__paper_arxiv_affiliations:}
      }
      {\exp_args:NV \author \g__paper_author_list_tl}
    \str_if_eq:VnT \paperstyle {lncs}
      {
        \exp_args:NV \authorrunning \g__paper_running_tl
        \__paper_lncs_institutes:
      }
  }
\NewDocumentCommand \RenderAnonymousAuthors {}
  {
    \str_case:VnF \paperstyle
      {
        {lipics}{
          \author{Anonymous}{\mbox{}}{}{}{}
          \authorrunning{Anonymous}
          \Copyright{Anonymous}
        }
        {lncs}{\author{Anonymous}\authorrunning{Anonymous}\institute{}}
      }
      {\author{Anonymous}}
  }
\ExplSyntaxOff

\ifnum\anonymousbuild=1\relax
  \RenderAnonymousAuthors
\else
  \PaperAuthor{
  name = {Johannes Meintrup},
  running-name = {J. Meintrup},
  affiliation = {THM, University of Applied Sciences Mittelhessen, Giessen, Germany},
  email = {johannes.meintrup@mni.thm.de},
  orcid = {0000-0003-4001-1153},
  funding = {Funded by the Deutsche Forschungsgemeinschaft (DFG, German Research Foundation) -- 571642628.}
}

  \RenderPaperAuthors
\fi
\begin{document}
\ifnum\linenumbersbuild=1\relax\linenumbers\else\nolinenumbers\fi
\maketitle

\begin{abstract}
A temporal graph is a sequence of graphs, called snapshots, on a common
set of $n$ vertices.
Temporal exploration asks for a shortest walk visiting every vertex
by traversing at most one edge of the current snapshot per time step.
For connected snapshots, Bastide et al. [SODA'27] proved an upper bound
of $O(n^{3/2}\sqrt{D\log n})$, where $D$ is the average temporal maximum
degree, and Carnevale [arXiv'26] proved a lower bound of
$\Omega(nD\log(2n/D))$.
We give a simple deterministic polynomial-time algorithm that explores
such temporal graphs of sufficiently large lifetime in
$O(nD\log^3(1+n/D))$ time steps, matching the lower bound up to a factor
of $O(\log^2(1+n/D))$.
As a consequence, we obtain an $O(n\log^3 n)$ bound for bounded maximum
snapshot degree and when the union of all snapshots has $O(n)$ edges,
for example, when it is planar or excludes a fixed minor.
The same bound holds whenever every snapshot contains a Hamilton path
or, more generally, a spanning tree of bounded maximum degree.
\end{abstract}

\section{Introduction}
\label{sec:introduction}
A temporal graph is a sequence of graphs, called snapshots, on the same
$n$ vertices. In temporal exploration, an agent knows the sequence in
advance and must visit all vertices in as few time steps as possible. At each
time step it may wait or traverse one edge of the current snapshot.
Even deciding whether an exploration exists within the given lifetime
is NP-complete~\cite{MichailS16}. We call a temporal graph connected
if every snapshot is connected. Every connected temporal graph can be
explored given a sufficiently large lifetime~\cite{ErlebachHK21,MichailS16}.
Even in this setting, finding a shortest exploration remains NP-hard,
as does approximating the optimum within a factor of $O(n^{1-\varepsilon})$
for any fixed $\varepsilon>0$~\cite{ErlebachHK21}.

The worst-case exploration time for connected temporal graphs is
$\Theta(n^2)$~\cite{ErlebachHK21}.
To obtain faster explorations, researchers have studied bounded snapshot degree~\cite{ErlebachS18,ErlebachKLSS19},
few missing edges per snapshot~\cite{ErlebachS22a,LahtinZ27},
and symmetries~\cite{DogeasEKJMW24,KammerKM27},
among other restrictions~\cite{Adamson25,AdamsonGMZ22,Duncan25,IlcinkasW18,IlcinkasW21}.
Recently, Bastide et al.~\cite{BastideGMRS27} proved an upper bound of
$O(n^{3/2}\sqrt{D\log n})$ in terms of the average temporal maximum
degree $D$, obtained by averaging each vertex's maximum degree over time.
Both the maximum snapshot degree and the average degree of the footprint
(the union of all snapshots) bound $D$ from above.
For graphs of average temporal maximum degree at most $D$,
Carnevale~\cite{Carnevale26} proved a lower bound of
$\Omega(nD\log(2n/D))$ for $D$ above some absolute constant.

\smallpar{Our results.}
We denote by $\Texp{\tg}$ the minimum number of time steps needed
to explore $\tg$. Our main result is the following.
\begingroup
\renewcommand{\thetheorem}{\arabic{theorem}}
\begin{restatable}{theorem}{degreeExploration}\label{thm:exploration}
Let $\tg$ be a connected temporal graph on $n$ vertices with
sufficiently large lifetime and average temporal maximum degree $D$.
\[
  \Texp{\tg}=O\bigl(nD\log^3(1+n/D)\bigr).
\]
\end{restatable}
\def\theproposition{\arabic{theorem}}
\begin{restatable}{proposition}{explorationRunningTime}
\label{prop:exploration-running-time}
An exploration within the bounds of \Cref{thm:exploration}
can be computed in polynomial time.
\end{restatable}
\endgroup
Our bound matches the lower bound~\cite{Carnevale26} up to a factor of
$O(\log^2(1+n/D))$ and settles several basic open cases up to logarithmic
factors.
In particular, we obtain an $O(n\log^3 n)$ bound for bounded maximum
snapshot degree and for footprints with $O(n)$ edges, including planar
graphs, graphs of bounded treewidth, and graphs excluding a fixed minor.
The same bound holds whenever every snapshot admits a spanning tree
of bounded maximum degree, since we can restrict each snapshot to such
a tree.
For all these classes, there was previously a polynomial gap between
the known upper and lower bounds.
This includes the case where every snapshot contains a Hamilton path,
for which the known lower bound is
$\Omega(n\log n)$~\cite{ErlebachHK21,DogeasEKJMW24}.

\smallpar{Our techniques.}
Our results are achieved using a simple algorithm, described below.
We first reduce the case of bounded average temporal maximum degree to that
of bounded maximum degree per snapshot using a basic transformation.
Temporal walks in the transformed graph can be mapped back to temporal walks
in the original graph without affecting the asymptotic exploration time.
We next strengthen a reachability lemma of Bastide et al.~\cite{BastideGMRS27},
which states that among sufficiently many vertices, there is a pair of
distinct vertices such that one can reach the other within a block of a
given length, where the required number of vertices depends on the average
temporal maximum degree.
We refine their counting argument to obtain lower bounds on the number
of reachable pairs rather than merely establishing the existence of one.
The uniform degree bound obtained by our reduction allows us to exploit
this stronger statement in the subsequent analysis.
Representing the reachability relation of a block as a bipartite graph,
we use these bounds to establish the existence of a $k$-factor, that is,
a spanning $k$-regular subgraph, where $k$ grows linearly with the block
length up to a factor depending on the maximum snapshot degree.

Turning back to exploration, we construct a time-inhomogeneous Markov
chain whose transition matrices correspond to uniform choices among the
edges of these $k$-factors.
Since we work with $k$-factors, all transition matrices are doubly
stochastic and thus have the uniform distribution as a common stationary
distribution.
Starting with this distribution, every position of the random walk
through the Markov chain is uniformly distributed over the vertex set.
We arrange blocks of dyadic lengths according to the so-called ruler
function, resulting in block lengths proportional to the sequence
\[
  1,2,1,4,1,2,1,8,1,2,1,4,1,2,1,16,\ldots
\]
up to a maximum length at which the bipartite reachability graphs are
complete.
The intuition behind this arrangement is to ensure that the probability
that the random walk occupies the same vertex at two different block
boundaries decreases with the number of blocks between them.
By construction, among any $h$ consecutive blocks between two blocks
of maximum length, there is a block whose length is at least
proportional to $h$.
Since longer blocks admit larger $k$-factors, we can use this block
to bound the return probability, that is, the probability that the
random walk returns to its current vertex after another $h$
transitions, by $O(1/h)$.
The blocks with complete bipartite reachability graphs reset the
distribution to uniform independently of the preceding trajectory.
Combining these properties, we show that a random walk through this
Markov chain leaves sufficiently few vertices unvisited in expectation,
so that the remaining vertices can be visited individually using a
greedy algorithm within our desired time bound.
Finally, we construct such a walk deterministically using the so-called
method of conditional expectations.
The idea is to fix the random variables one by one such that the
expected number of distinct vertices visited, conditioned on the
variables fixed so far, does not decrease in any step.
The resulting algorithm requires only a fixed arrangement of blocks,
a computation of the $k$-factors for each block, and a derandomized
random walk through the resulting Markov chain.

Section~\ref{sec:preliminaries} gives the necessary preliminaries.
In Section~\ref{sec:upper-bound}, we present our algorithm and prove
the above results.

\section{Preliminaries}\label{sec:preliminaries}
We write $[k]=\{1,\ldots,k\}$ for every positive integer $k$.
All logarithms are to base two. Unless stated otherwise, all graphs
are simple and undirected.
A \emph{$k$-factor} of a graph $G$ is a spanning $k$-regular
subgraph of $G$.

A \emph{temporal graph} $\tg=(G_1,\ldots,G_L)$ consists of graphs
$G_t=(V,E_t)$ on a common vertex set $V$. We use $n\coloneq |V|$ throughout.
We call $L$ the \emph{lifetime} of $\tg$ and $G_t$ the \emph{snapshot} at
time step $t$.
A temporal graph is \emph{connected} if every snapshot is connected.
The \emph{footprint} of $\tg$ is the graph $G=(V,\bigcup_{t\in[L]}E_t)$.
The \emph{average temporal maximum degree} of $\tg$ is
\[
  D(\tg)=\frac{1}{n}\sum_{u\in V}\max_{t\in[L]}\deg_{G_t}(u).
\]
The \emph{maximum snapshot degree} of $\tg$ is
$\max_{t\in[L]}\max_{u\in V}\deg_{G_t}(u)$.
A \emph{temporal walk} starting at time $t$ is a vertex sequence
$W=(u_0,\ldots,u_k)$ with $t\ge 1$ and $t+k-1\le L$ satisfying
$u_{i+1}=u_i$ or $\{u_i,u_{i+1}\}\in E_{t+i}$ for every $0\le i<k$.
For brevity, we commonly say that a temporal walk uses time step $t$
if it traverses an edge of $G_t$ or waits at time step $t$, and refer
to the edges of $G_t$ as the edges of time step $t$.
The \emph{timespan} (or \emph{length}) of $W$ is the number $k$ of
time steps it uses, including waiting time steps.
For vertices $u,v\in V$ and $1\le t_1\le t_2\le L+1$, we write
$u\xrightarrow{[t_1,t_2)}v$ if there is a temporal walk from $u$ to $v$
using the time steps between $t_1$ and $t_2-1$, inclusive.
We write $V(W)=\{u_0,\ldots,u_k\}$ for the set of vertices visited by 
a temporal walk $W$.
An \emph{exploration} of $\tg$ is a temporal walk starting at time step $1$
with $V(W)=V$. We define $\Texp{\tg}$ as the minimum timespan of an
exploration of $\tg$.
A \emph{block} $[t_1,t_2)$, where $1\le t_1<t_2\le L+1$, consists of the
$\ell=t_2-t_1$ consecutive time steps $t_1,\ldots,t_2-1$.
The \emph{block boundaries} are $t_1$ and $t_2$.
The position of a temporal walk at
these boundaries is the vertex occupied immediately before time step
$t_1$ and immediately after time step $t_2-1$, respectively.
Consecutive blocks share a boundary.
For $1\le t_1\le t_2\le L+1$, let $R_{t_1,t_2}(u)$ denote the set of
vertices reachable from $u$ by a temporal walk using the time steps
between $t_1$ and $t_2-1$, inclusive.
In particular, $R_{t_1,t_1}(u)=\{u\}$. 
The \emph{bipartite reachability graph} $H_{t_1,t_2}$ of a block $[t_1,t_2)$
consists of two copies $V_{\mathrm L}$ and $V_{\mathrm R}$ of $V$,
representing the vertices at the beginning and end of the block,
respectively. There is an edge between $u_{\mathrm L}$ and
$v_{\mathrm R}$ if and only if $u\xrightarrow{[t_1,t_2)}v$.
When convenient, we view these edges as directed from left to right.

We use the following direct implication of the reachability lemma of
Erlebach, Hoffmann, and Kammer~\cite[Lemma~2.1]{ErlebachHK21}.
\begin{lemma}\label{lem:reachability}
Let $\tg$ be a connected temporal graph on $n$ vertices with lifetime
$L$. For every $u\in V$ and every $t\ge1$ with $t+n-1\le L+1$,
we have $R_{t,t+n-1}(u)=V$.
\end{lemma}

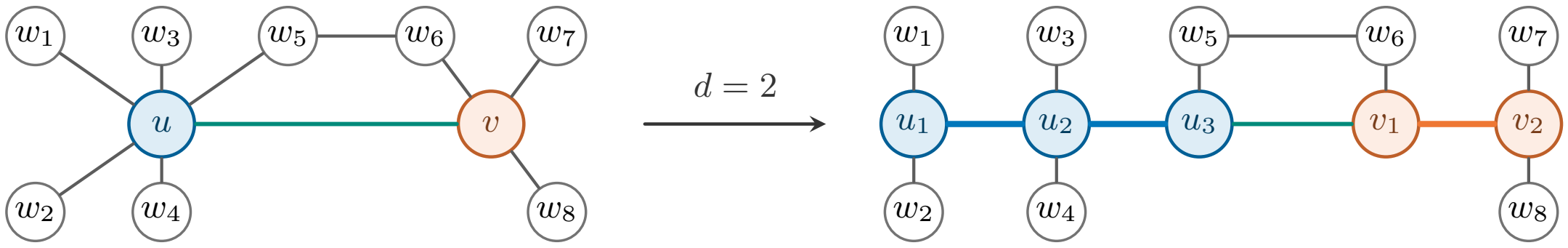
\begin{figure}[!t]
\centering
\adjustbox{max width=\linewidth}{
\begin{tikzpicture}[
  font=\footnotesize,line cap=round,
  vertex/.style={circle,inner sep=0pt,minimum size=15pt,
    draw=black!55,fill=white,line width=.65pt},
  center vertex/.style={vertex,minimum size=17pt,draw=#1!80!black,
    fill=#1!13,text=#1!50!black,line width=.85pt},
  spoke/.style={draw=black!64,line width=.8pt},
  copy path/.style={draw=#1,line width=1.6pt},
  shared edge/.style={draw=T-Q-V3!90!black,line width=1.1pt}]
\node[center vertex=T-Q-V1] (u) at (1.15,0) {$u$};
\node[center vertex=T-Q-V4] (v) at (4.15,0) {$v$};
\foreach \i/\x in {1/8,2/9.3,3/10.6}
  \node[center vertex=T-Q-V1] (u\i) at (\x,0) {$u_{\i}$};
\foreach \i/\x in {1/12.3,2/13.6}
  \node[center vertex=T-Q-V4] (v\i) at (\x,0) {$v_{\i}$};
\draw[copy path=T-Q-V1] (u1) -- (u2) (u2) -- (u3);
\draw[copy path=T-Q-V4] (v1) -- (v2);
\draw[shared edge] (u) -- (v) (u3) -- (v1);
\foreach \i/\x/\y/\original/\assigned in {
    1/0/.8/u/u1,2/0/-.8/u/u1,3/1.15/.8/u/u2,4/1.15/-.8/u/u2,
    5/2.3/.8/u/u3,6/3.55/.8/v/v1,7/4.75/.8/v/v2,8/4.75/-.8/v/v2}{
  \node[vertex] (a\i) at (\x,\y) {$w_{\i}$};
  \node[vertex] (b\i) at (\assigned.center |- 0,\y) {$w_{\i}$};
  \draw[spoke] (\original) -- (a\i) (\assigned) -- (b\i);
}
\draw[spoke] (a5) -- (a6) (b5) -- (b6);
\draw[->,>=stealth,black!80,line width=.85pt] (5.55,0) -- (7.2,0)
  node[midway,above=3pt] {$d=2$};
\end{tikzpicture}}
\caption{One snapshot with $d=2$, $d_u=6$ and $d_v=4$. The blue and
orange paths replace $u$ and $v$, respectively. The edge $\{u,v\}$
becomes $\{u_3,v_1\}$. Each $w_i$ has degree at most two in every
snapshot and thus has only one copy.}
\label{fig:replacement}
\end{figure}

To reduce the maximum snapshot degree to roughly the average temporal
maximum degree, we replace vertices of above-average temporal maximum
degree by paths that are present in every snapshot.
In each snapshot, we distribute the incident edges of each such vertex
among the vertices of its path to bound their degrees.
Traversing an edge of such a path can be emulated by waiting at the
corresponding vertex in the original graph.
\Cref{fig:replacement} illustrates the construction for one snapshot.
The reduction is essentially folklore; a similar reduction for static
graphs is mentioned e.g.~by Goldberg and Tarjan~\cite{goldberg1988new}.

\begin{lemma}\label{lem:degree-reduction}
Let $\tg$ be a connected temporal graph on $n$ vertices with
$D(\tg)\le D$ and $D\ge1$.
In polynomial time, we can construct a connected temporal graph
$\widehat{\tg}$ with the same lifetime, at most $2n$ vertices, and
maximum snapshot degree at most $\lceil D\rceil+2$, such that any
temporal walk in $\widehat{\tg}$ can be mapped to a temporal walk
in $\tg$ with the same starting time and length, and any exploration
of $\widehat{\tg}$ maps to an exploration of $\tg$.
\end{lemma}
\begin{proof}
Let $d=\lceil D\rceil$ and $d_u=\max_{t\in[L]}\deg_{G_t}(u)$ for
each $u\in V$.
We replace each $u$ by a path on $\max\{1,\lceil d_u/d\rceil\}$
vertices, called \emph{copies of $u$}, whose edges are present in every
snapshot.
In each snapshot, we distribute the edges incident to each vertex
among its copies, assigning at most $d$ edges to each copy.
By construction, $\widehat{\tg}$ is connected, has the same lifetime
as $\tg$, and has maximum snapshot degree at most $d+2$.
Its number of vertices is at most
\[
  \sum_{u\in V}\max\{1,\lceil d_u/d\rceil\}
  \le n+\frac{1}{d}\sum_{u\in V}d_u
  =n+\frac{nD(\tg)}{d}\le 2n.
\]
Mapping each copy to its original vertex turns traversals of path
edges into waits and preserves all other steps of a temporal walk.
Since every vertex has a copy, this also maps explorations of
$\widehat{\tg}$ to explorations of $\tg$.
The construction and the mapping take polynomial time.
\end{proof}

The classical max-flow min-cut and integrality theorems imply the
following characterization of $k$-factors in bipartite graphs;
see e.g.~\cite[Lemma~2.1]{LiuQSS08}.
\begin{lemma}\label{lem:bipartite-factor}
Let $H$ be a bipartite graph with vertex sets $V_{\mathrm L}$ and
$V_{\mathrm R}$ of size $n$ each, and let $e(A,B)$ denote the number
of edges between $A\subseteq V_{\mathrm L}$ and $B\subseteq V_{\mathrm R}$.
Then $H$ contains a $k$-factor if and only if
\[
  e(A,B)\ge k(|A|+|B|-n)
\]
for all such sets $A$ and $B$.
Moreover, such a $k$-factor can be computed in polynomial time.
\end{lemma}

\section{A Nearly Tight Exploration Bound}\label{sec:upper-bound}

By \Cref{lem:degree-reduction}, we may w.l.o.g. assume that the maximum
snapshot degree is bounded by $d=O(D)$. For the remainder of this section,
let $\tg$ be a connected temporal graph on $n$ vertices with maximum
snapshot degree at most $d$.

The following lemma strengthens a reachability lemma of
Bastide et al.~\cite[Lemma~1.8]{BastideGMRS27}.
While they use a counting argument to establish the existence of
a single reachable pair, we refine their argument to count reachable
pairs, exploiting the uniform degree bound obtained by our reduction.
Our proof is an adaptation of their proof, and we retain their terminology.
The intuition is as follows.
For each vertex $u\in V$, we choose a set $W(u)$ of vertices that $u$
can reach and from which $u$ is reachable within the block.
The more such sets contain a common vertex $v$, the more reachable
pairs we can guarantee among the corresponding vertices by constructing
temporal walks via $v$ or one of its neighbors.

\begin{lemma}\label{lem:reachable-sets}
Let $[t_1,t_2)$ be a block in $\tg$ with $1\le\ell=t_2-t_1\le n$.
There exist sets $W(u)\subseteq V$ of size $m=\lceil\ell/2\rceil$,
one for each $u\in V$, with the following properties.
\begin{enumerate}
\item For every $u\in V$ and $v\in W(u)$, we have
      $u\xrightarrow{[t_1,t_2)}v$ and $v\xrightarrow{[t_1,t_2)}u$.
\item For every $v\in V$ and every nonempty set
      $U\subseteq\{u\in V:v\in W(u)\}$, there exists a vertex $w\in U$
      such that at least $|U|/d$ ordered pairs $(u,u')\in U\times U$
      satisfy $u\xrightarrow{[t_1,t_2)}u'$ and $w\in\{u,u'\}$.
\end{enumerate}
\end{lemma}
\begin{proof}
For convenience, we renumber the time steps of the block from $1$ to $\ell$.
For each $u\in V$, we define the \emph{forward ball} and
\emph{backward ball} of $u$ at time step $t$ as follows:
\[
\begin{aligned}
  F(u,t)&=\{v\in V:u\xrightarrow{[1,t+1)}v\},\\
  B(u,t)&=\{v\in V:v\xrightarrow{[t,\ell+1)}u\}.
\end{aligned}
\]
In particular, $F(u,0)=B(u,\ell+1)=\{u\}$.
The forward balls are increasing and the backward balls are decreasing
with $t$. For each $t\in[\ell]$, let $S_t(u)=F(u,t-1)\cap B(u,t+1)$.

We first construct the sets $W(u)$ and verify the first property.
Fix $u\in V$. If $S_t(u)=V$ for some $t\in[\ell]$, we can choose
any $m$ vertices for $W(u)$.
Otherwise, since $u\in S_t(u)$ and $G_t$ is connected, for every
$t\in[\ell]$ there exists an edge $\{v_t(u),w_t(u)\}$ of $G_t$
with $v_t(u)\notin S_t(u)$ and $w_t(u)\in S_t(u)$.
Fix such an edge and say that $u$ \emph{records} $v_t(u)$ at time
step $t$. By construction, $v_t(u)\in F(u,t)\cap B(u,t)$.
Each vertex is recorded by $u$ at most twice, since recording a vertex
$v$ at three time steps $t<t'<t''$ implies
\[
  v\in F(u,t)\cap B(u,t'')\subseteq S_{t'}(u),
\]
contradicting $v_{t'}(u)\notin S_{t'}(u)$.
Thus, $u$ records at least $m=\lceil\ell/2\rceil$ distinct vertices,
any $m$ of which we can choose for $W(u)$.
Since every recorded vertex is contained in $F(u,\ell)\cap B(u,1)$,
the first property follows.

For the second property, fix $v\in V$ and a nonempty set
$U\subseteq\{u\in V:v\in W(u)\}$.
If $S_t(u)=V$ for some $u\in U$ and $t\in[\ell]$, then $u$ can
reach every vertex in $U$ and the claim follows.
Otherwise, for each $u\in U$, fix a time step $t(u)$ at which $u$
records $v$. 
For each $t\in[\ell]$, view each edge of $G_t$ as two oppositely
directed arcs and number the outgoing arcs of each vertex from $1$
to its degree.
Recall that $w_{t(u)}(u)$ is the neighbor of $v$ in $S_{t(u)}(u)$
via which $u$ records $v$ at time step $t(u)$.
Since every snapshot has maximum degree at most $d$, there are at
most $d$ possible numbers for the arcs from $v$ to $w_{t(u)}(u)$
in $G_{t(u)}$ over all $u\in U$.
By the pigeonhole principle, there exists a set $U'\subseteq U$
of size at least $|U|/d$ such that these arcs have the same number
for all $u\in U'$.
In particular, any two vertices in $U'$ that record $v$ at the same
time step do so via the same neighbor of $v$.
Consider any two distinct vertices $u,u'\in U'$ with $t(u)\le t(u')$.
If $t(u)<t(u')$, then $v\in F(u,t(u))\cap B(u',t(u'))$.
Hence, we can construct a temporal walk from $u$ to $u'$ via $v$.
Otherwise, let $t=t(u)=t(u')$. By the choice of $U'$, we have
$w_t(u)=w_t(u')\in S_t(u)\cap S_t(u')$, so we can construct
a temporal walk from $u$ to $u'$ via this common neighbor.

Consequently, for any two distinct vertices in $U'$, one can reach
the other within the block. Including the possibility of waiting
throughout the block, for every $w\in U'$ there are at least
$|U'|\ge |U|/d$ ordered pairs $(u,u')\in U\times U$ satisfying
$u\xrightarrow{[1,\ell+1)}u'$ and $w\in\{u,u'\}$.
\end{proof}

For a fixed block, we want to choose $k$ reachable destinations
for each starting vertex, with each destination chosen by exactly
$k$ starting vertices. In the bipartite reachability graph, this
amounts to finding a $k$-factor.
To establish its existence, we use the sets from
\Cref{lem:reachable-sets} to obtain the lower bounds on the number
of edges between vertex sets required by \Cref{lem:bipartite-factor}.
\begin{lemma}\label{lem:regular-reachability}
Let $[t_1,t_2)$ be a block in $\tg$ with $1\le\ell=t_2-t_1\le n$.
Its bipartite reachability graph $H_{t_1,t_2}$ contains a $k$-factor
with $k\ge\ell/(16d)$.
\end{lemma}
\begin{proof}
Let $k=\lceil\ell/(16d)\rceil$.
If $k=1$, waiting throughout the block gives a perfect matching
in $H_{t_1,t_2}$, so the claim follows.
Otherwise, $k\le\ell/(8d)$ and hence $2k(d+1)\le\lceil\ell/2\rceil$.
By \Cref{lem:bipartite-factor}, it suffices to show that
\[
  e(A,B)\ge k(|A|+|B|-n)
\]
for all $A,B\subseteq V$, where $e(A,B)$ counts the ordered pairs
$(u,v)\in A\times B$ with $u\xrightarrow{[t_1,t_2)}v$.
Let $X=A\cap B$ and $Y=V\setminus(A\cup B)$.
For each $u\in X$, let $c(u)$ count the reachable ordered pairs
$(v,w)\in A\times B$ with $u\in\{v,w\}$, and let
$Z=\{u\in X:c(u)<2k\}$.
Since each pair contributes to at most two of these counts,
\[
  2e(A,B)\ge\sum_{u\in X}c(u)\ge 2k(|X|-|Z|).
\]
As $|A|+|B|-n=|X|-|Y|$, it remains to show that $|Z|\le |Y|$.
Choose the sets $W(u)$ of size $m=\lceil\ell/2\rceil$ as in
\Cref{lem:reachable-sets}.
For each $u\in Z$, every vertex $v\in W(u)\setminus Y$ gives a
distinct pair counted by $c(u)$, namely $(u,v)$ if $v\in B$ and
$(v,u)$ otherwise. Hence, $|W(u)\cap Y|\ge m-2k$.
Conversely, for each $v\in Y$, let $U_v=\{u\in Z:v\in W(u)\}$.
If $U_v\ne\emptyset$, the second property of \Cref{lem:reachable-sets}
guarantees a vertex $u\in U_v$ with $c(u)\ge |U_v|/d$, since
$U_v\times U_v\subseteq A\times B$.
As $u\in Z$, we obtain $|U_v|\le 2kd$.
Counting the pairs $(u,v)\in Z\times Y$ with $v\in W(u)$ gives
\[
  (m-2k)|Z|
  \le\sum_{u\in Z}|W(u)\cap Y|
  =\sum_{v\in Y}|U_v|
  \le 2kd|Y|
  \le(m-2k)|Y|.
\]
Hence, $|Z|\le |Y|$, as required.
\end{proof}

Recall from the introduction that we construct a Markov chain whose
transition matrices correspond to uniform choices among the edges of
$k$-factors of bipartite reachability graphs of consecutive blocks.
We next describe how we arrange these blocks.
A similar hierarchical arrangement is implicit in the recursive
constructions of Dogeas et al.~\cite{DogeasEKJMW24} and Kammer, Kiefer,
and Meintrup~\cite{KammerKM27}.
We simplify their construction scheme by specifying the block lengths
directly and periodically inserting blocks with complete bipartite
reachability graphs.
Using the $k$-factors obtained from \Cref{lem:regular-reachability},
we describe the entire sequence of blocks by a single Markov chain,
avoiding a recursive construction and analysis altogether.

Let $r=\max\{1,\lceil\log(n/d)\rceil\}$ and $m=2^r$.
Let $\nu_2$ denote the \emph{ruler function}, where $\nu_2(j)$ is
defined as the largest integer $a$ such that $2^a$ divides $j$,
for every positive integer $j$.
We define the length of block $j$ as
\[
  \ell_j=\min\{n-1,d\,2^{\nu_2(j)}\}.
\]
Whenever $j$ is a multiple of $m$, we have $\ell_j=n-1$, and hence
every vertex can reach every other vertex within block $j$.
We call these blocks \emph{reset blocks} and refer to each sequence
of $m-1$ blocks between consecutive reset blocks, as well as the
first $m-1$ blocks, as a \emph{phase}.
For each $0\le a<r$, exactly $m/2^{a+1}$ blocks of a phase satisfy
$\nu_2(j)=a$ and thus have length at most $d2^a$.
Consequently, each such group of blocks contributes at most $dm/2\le n$
time steps, and the timespan of a phase is at most $rdm/2\le nr$.

Let $[t_{j-1},t_j)$ be block $j$, with $t_0=1$ and
$t_j=t_{j-1}+\ell_j$.
By \Cref{lem:regular-reachability}, the bipartite reachability graph
$H_{t_{j-1},t_j}$ contains a $k_j$-factor with $k_j\ge\ell_j/(16d)$.
For each block $j$, fix such a $k_j$-factor $\widehat H_j$.
For each reset block, we choose $\widehat H_j=H_{t_{j-1},t_j}$, which
is a complete bipartite graph, and thus $k_j=n$.

We define a time-inhomogeneous Markov chain on $V$ with transition
matrices $P_j$ given by
\[
  P_j(u,v)=
  \begin{cases}
    1/k_j & \text{if }u_{\mathrm L}v_{\mathrm R}\in E(\widehat H_j),\\
    0 & \text{otherwise.}
  \end{cases}
\]
Every row and column of $P_j$ has $k_j$ entries equal to $1/k_j$, so
$P_j$ is doubly stochastic and
\begin{equation}\label{eq:transition-bound}
  \max_{u,v\in V} P_j(u,v)\le \frac{16d}{\ell_j}.
\end{equation}
In a reset block, all entries of $P_j$ equal $1/n$, so the vertex
at the end of the block is uniformly distributed over $V$,
independently of the preceding trajectory.
Starting the Markov chain with the uniform distribution therefore
ensures that every phase starts with the uniform distribution and
that the trajectories within distinct phases are mutually independent.

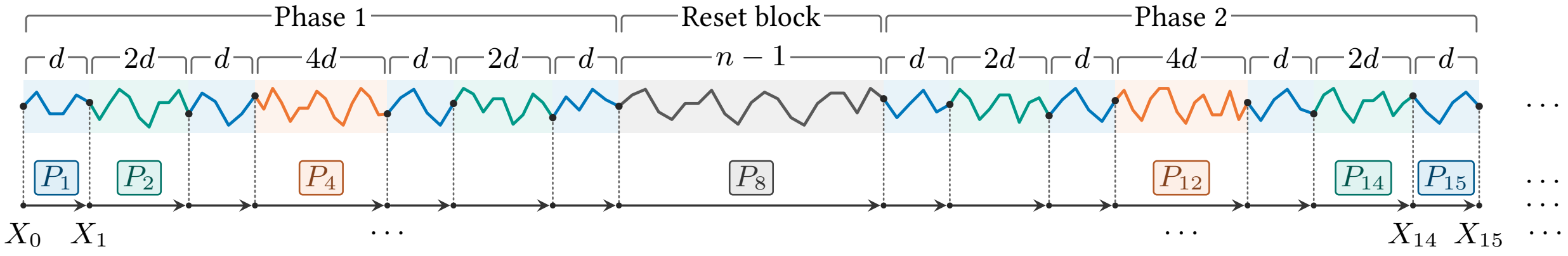
\begin{figure}[!t]
\centering
\adjustbox{max width=\linewidth}{
\begin{tikzpicture}[
  x=.70cm, y=1cm, font=\footnotesize, line join=round, line cap=round,
  bracket/.style={draw=black!60, line width=.55pt, rounded corners=1pt},
  duration/.style={fill=white, inner xsep=1pt, inner ysep=1pt},
  matrix label/.style={rounded corners=1pt, inner xsep=1.5pt,
    inner ysep=1.5pt, line width=.5pt, draw=#1!75!black,
    fill=#1!12, text=#1!55!black},
  transition/.style={->, >=stealth, draw=black!80, line width=.65pt,
    shorten <=1pt, shorten >=1pt}]
\colorlet{shortblock}{T-Q-V1}
\colorlet{mediumblock}{T-Q-V3}
\colorlet{longblock}{T-Q-V4}
\colorlet{resetblock}{black!65}

\foreach \leftend/\rightend/\lengthlabel/\shadecolor in
    {0/1/d/shortblock,1/2.5/2d/mediumblock,
     2.5/3.5/d/shortblock,3.5/5.5/4d/longblock,
     5.5/6.5/d/shortblock,6.5/8/2d/mediumblock,
     8/9/d/shortblock,9/13/{n-1}/resetblock,
     13/14/d/shortblock,14/15.5/2d/mediumblock,
     15.5/16.5/d/shortblock,16.5/18.5/4d/longblock,
     18.5/19.5/d/shortblock,19.5/21/2d/mediumblock,
     21/22/d/shortblock}{
  \fill[\shadecolor!9] (\leftend,-.28) rectangle (\rightend,.28);
  \draw[bracket] (\leftend+.04,.35) -- (\leftend+.04,.52)
    -- (\rightend-.04,.52) -- (\rightend-.04,.35);
  \node[duration] at ({(\leftend+\rightend)/2},.52) {$\lengthlabel$};
}

\foreach \leftend/\rightend/\phaselabel in
    {0/9/{Phase 1},9/13/{Reset block},13/22/{Phase 2}}{
  \draw[bracket] (\leftend+.04,.79) -- (\leftend+.04,.96)
    -- (\rightend-.04,.96) -- (\rightend-.04,.79);
  \node[duration] at ({(\leftend+\rightend)/2},.96) {\phaselabel};
}

\newcommand{\walkpiece}[6]{%
  \begin{scope}[shift={(#1,0)}]
    \draw[#3,line width=.9pt] (0,#4)
      foreach \h [count=\j] in {#6} { -- ({#2*\j/#5},\h) };
  \end{scope}}
\walkpiece{0}{1}{shortblock}{0}{5}{.15,-.08,-.08,.12,.04}
\walkpiece{1}{1.5}{mediumblock}{.04}{10}
  {-.14,.03,.18,.1,-.12,-.22,.04,.04,.17,-.08}
\walkpiece{2.5}{1}{shortblock}{-.08}{5}{.14,.05,-.2,-.08,.11}
\walkpiece{3.5}{2}{longblock}{.11}{15}
  {-.03,.19,.04,-.16,-.02,-.02,.16,.08,-.12,-.2,
   .03,.19,.1,-.09,-.08}
\walkpiece{5.5}{1}{shortblock}{-.08}{5}{.09,.18,-.07,-.2,.03}
\walkpiece{6.5}{1.5}{mediumblock}{.03}{10}
  {.19,.13,-.06,.08,.08,-.19,-.09,.13,.04,-.12}
\walkpiece{8}{1}{shortblock}{-.12}{5}{.1,-.04,.18,.07,0}

\walkpiece{9}{4}{resetblock}{0}{20}
  {.12,.18,-.06,-.14,.03,.03,.17,-.08,-.19,.04,
   .15,.08,-.12,-.2,.03,.14,.14,-.07,.19,.08}

\walkpiece{13}{1}{shortblock}{.08}{5}{-.12,.03,.17,-.06,.02}
\walkpiece{14}{1.5}{mediumblock}{.02}{10}
  {.18,.08,-.14,-.03,.12,.12,-.17,.04,.09,-.1}
\walkpiece{15.5}{1}{shortblock}{-.1}{5}{.07,.19,-.04,-.16,.06}
\walkpiece{16.5}{2}{longblock}{.06}{15}
  {.17,-.04,-.15,.08,.19,.19,-.06,-.18,.04,.12,
   -.09,-.09,.16,-.14,.04}
\walkpiece{18.5}{1}{shortblock}{.04}{5}{-.15,.07,.18,-.03,-.08}
\walkpiece{19.5}{1.5}{mediumblock}{-.08}{10}
  {.12,.19,-.04,-.17,.06,.06,.15,-.1,.03,.11}
\walkpiece{21}{1}{shortblock}{.11}{5}{-.06,-.18,.04,.15,0}

\foreach \pos/\heightval [count=\j from 0] in
    {0/0,1/.04,2.5/-.08,3.5/.11,5.5/-.08,6.5/.03,
     8/-.12,9/0,13/.08,14/.02,15.5/-.1,
     16.5/.06,18.5/.04,19.5/-.08,21/.11,22/0}{
  \coordinate (state-\j) at (\pos,-1.05);
  \draw[black!60, densely dotted, line width=.5pt]
    (\pos,\heightval) -- (state-\j);
  \fill[black!85] (\pos,\heightval) circle[radius=1.1pt];
  \fill[black!85] (state-\j) circle[radius=.9pt];
}

\foreach \j in {0,1,14,15}{
  \node[below=5pt,inner sep=0pt] at (state-\j) {$X_{\j}$};
}
\node at (5.5,-1.34) {$\ldots$};
\node at (17.5,-1.34) {$\ldots$};

\foreach \j [count=\prev from 0] in {1,...,15}{
  \draw[transition] (state-\prev) -- (state-\j);
}

\foreach \prev/\j/\shadecolor in
    {0/1/shortblock,1/2/mediumblock,3/4/longblock,
     7/8/resetblock,11/12/longblock,
     13/14/mediumblock,14/15/shortblock}{
  \path (state-\prev) -- (state-\j)
    node[midway,above=3pt,matrix label=\shadecolor] {$P_{\j}$};
}

\node at (23,0) {$\cdots$};
\node at (23,-.80) {$\cdots$};
\node at (23,-1.05) {$\cdots$};
\node at (23,-1.34) {$\ldots$};
\end{tikzpicture}}
\caption{The arrangement of blocks for $r=3$ (not to scale), showing
two phases separated by a reset block of length $n-1$.
The positions $X_j$ of the random walk through $\mathcal M$ correspond
to the vertices visited at the block boundaries, and the transition
matrices $P_j$ correspond to the $k$-factors of the bipartite
reachability graphs of the respective blocks.}
\label{fig:phase}
\end{figure}

For the remainder of this section, we fix the Markov chain
$\mathcal M=(\pi,P_1,P_2,\ldots)$ constructed for $\tg$ as described
above, where $\pi$ is the uniform distribution on $V$.
Let $X_0,X_1,\ldots$ denote the successive positions of a random walk
through $\mathcal M$, with $X_0$ sampled according to $\pi$ and
$X_j$ sampled according to $P_j(X_{j-1},\cdot)$.
By construction, every realization of $\mathcal M$ can be
translated into a valid temporal walk in $\tg$ that visits vertex
$X_j$ at block boundary $t_j$.
Each $X_j$ is uniformly distributed over $V$ since the transition
matrices are doubly stochastic.
Moreover, the reset blocks ensure that the sequences of positions
within distinct phases are mutually independent.
\Cref{fig:phase} shows the block lengths, the transition matrices
$P_j$, and the positions $X_j$ at the block boundaries for $r=3$.

\suppressfloats[t]

The \emph{return probability} of $\mathcal M$ at $u\in V$ after $h$
transitions starting at $X_i=u$ is $\Pr[X_{i+h}=u\mid X_i=u]$.

\begin{lemma}\label{lem:return-probability}
For every $u\in V$ and all $i\ge0$ and $1\le h<m$, the return
probability of $\mathcal M$ satisfies
\[
  \Pr[X_{i+h}=u\mid X_i=u]\le\frac{32}{h}.
\]
\end{lemma}
\begin{proof}
Among $i+1,\ldots,i+h$ there is a multiple $j$ of
$2^{\lfloor\log h\rfloor}$. If block $j$ is a reset block, every
entry of $P_j$ equals $1/n\le32/h$.
Otherwise, $\ell_j\ge dh/2$, so every entry of $P_j$ is at most
$32/h$ by \eqref{eq:transition-bound}.
The largest entry of a product of doubly stochastic matrices is at
most the largest entry of any of its factors.
Consequently,
\[
  \Pr[X_{i+h}=u\mid X_i=u]
  =(P_{i+1}\cdots P_{i+h})(u,u)\le\frac{32}{h}.
\]
\end{proof}

Using the bound on the return probability of $\mathcal M$, we next
bound the probability of visiting a given vertex within a phase.

\begin{lemma}\label{lem:visit-probability}
For every $u\in V$ and every phase, the probability that $\mathcal M$
visits $u$ within the phase is at least $1/(d(1+32r))$.
\end{lemma}
\begin{proof}
Fix a vertex $u\in V$ and a phase, and renumber the positions within
the phase from $X_0$ to $X_{m-1}$ for convenience.
Let $Y$ count the occurrences of $u$ among these positions.
Since each $X_i$ is uniformly distributed over $V$, by linearity of
expectation we have
\[
  \bE[Y]=\sum_{i=0}^{m-1}\Pr[X_i=u]=\frac{m}{n}.
\]

We next bound the expected number of occurrences of $u$ conditioned
on the event that $\mathcal M$ visits $u$ within the phase.
Let $\tau$ be the first index $i$ with $X_i=u$, or $\infty$ if $Y=0$.
By the definition of $\tau$ and the Markov property, for every
$i$ with $0\le i<m$ and $\Pr[\tau=i]>0$, we obtain
\[
\begin{aligned}
  \bE[Y\mid\tau=i]
  &=1+\sum_{h=1}^{m-1-i}\Pr[X_{i+h}=u\mid\tau=i]\\
  &=1+\sum_{h=1}^{m-1-i}\Pr[X_{i+h}=u\mid X_i=u].
\end{aligned}
\]
By \Cref{lem:return-probability}, we obtain
\[
\begin{aligned}
  \bE[Y\mid\tau=i]
  &\le 1+32\sum_{h=1}^{m-1}\frac1h\\
  &\le 1+32\sum_{a=0}^{r-1}2^a\cdot\frac1{2^a}\\
  &=1+32r.
\end{aligned}
\]
The second inequality follows since $m=2^r$ and, for each $0\le a<r$,
the $2^a$ terms with $2^a\le h<2^{a+1}$ are each at most $1/2^a$.

Since $Y>0$ if and only if $\tau<\infty$, we can apply the law of
total expectation by conditioning on the possible values of $\tau$:
\[
\begin{aligned}
  \bE[Y\mid Y>0]
  &=\sum_{i=0}^{m-1}\Pr[\tau=i\mid Y>0]\bE[Y\mid\tau=i]\\
  &\le 1+32r.
\end{aligned}
\]

Since $\bE[Y]=\Pr[Y>0]\bE[Y\mid Y>0]$, we obtain
\[
  \Pr[Y>0]
  =\frac{\bE[Y]}{\bE[Y\mid Y>0]}
  \ge\frac{m}{n(1+32r)}
  \ge\frac{1}{d(1+32r)},
\]
as required.
\end{proof}

We now use the independence of the phases of $\mathcal M$ to bound
the expected number of vertices that remain unvisited after a
sufficient number of phases.

\begin{lemma}\label{lem:markov-chain}
After $rd(1+32r)$ phases, the expected number of vertices not visited
by $\mathcal M$ is at most $d$.
\end{lemma}
\begin{proof}
Let $K=d(1+32r)$.
By \Cref{lem:visit-probability}, for every vertex $u\in V$, the
probability that $\mathcal M$ visits $u$ within a phase is at least
$1/K$.
Since the phases are mutually independent, the probability that
$\mathcal M$ does not visit $u$ within the first $rK$ phases is at most
\[
  \left(1-\frac1K\right)^{rK}
  \le (e^{-1/K})^{rK}=e^{-r}\le 2^{-r}.
\]
Let $Z$ denote the number of vertices not visited by $\mathcal M$
within the first $rK$ phases.
By linearity of expectation, we obtain
\[
\begin{aligned}
  \bE[Z]
  &=\sum_{u\in V}\Pr[u\text{ is not visited within the first }rK
    \text{ phases}]\\
  &\le n2^{-r}\\
  &\le d,
\end{aligned}
\]
where the last inequality follows from $r\ge\log(n/d)$.
\end{proof}

We can now prove the main theorem.
\begingroup
\renewcommand{\thetheorem}{\arabic{theorem}}
\degreeExploration*
\endgroup
\begin{proof}
Let $\tg$ be a connected temporal graph on $n$ vertices with average
temporal maximum degree $D$.
By \Cref{lem:degree-reduction}, we obtain a connected temporal graph
$\tg'$ on $n'\le 2n$ vertices with maximum snapshot degree $d=O(D)$,
such that any exploration of $\tg'$ can be translated into an
exploration of $\tg$ of at most the same timespan.
We construct the Markov chain $\mathcal M$ for $\tg'$ as described
above, with $r=\max\{1,\lceil\log(n'/d)\rceil\}$.

Let $K=d(1+32r)$ and consider the first $rK$ phases of $\mathcal M$.
By \Cref{lem:markov-chain}, the expected number of vertices not
visited by $\mathcal M$ within these phases is at most $d$.
Consequently, there exists a realization of $\mathcal M$ that
visits all but at most $d$ vertices of $\tg'$.
By construction of $\mathcal M$, this realization can be translated
into a valid temporal walk in $\tg'$ that visits at least the same
vertices.
Since each phase takes at most $n'r$ time steps and each reset block
takes $n'-1$ time steps, the timespan of this temporal walk is at most
$rK\cdot n'r+(rK-1)(n'-1)$.
By \Cref{lem:reachability}, we can visit the remaining vertices one
by one in at most $d(n'-1)$ additional time steps.
Thus, the total number of time steps required to explore $\tg'$ is
at most
\[
\begin{aligned}
  &rK\cdot n'r+(rK-1)(n'-1)+d(n'-1)\\
  &=O(n'dr^3)\\
  &=O\bigl(n'd\log^3(1+n'/d)\bigr)\\
  &=O\bigl(nD\log^3(1+n/D)\bigr).
\end{aligned}
\]
Translating this exploration into an exploration of $\tg$ gives
the claimed bound.
\end{proof}

It remains to show how to deterministically compute a realization of
$\mathcal M$ that visits at least as many vertices as $\mathcal M$
visits in expectation.
To this end, we use the classical method of conditional
expectations~\cite{AlonS00}.
The idea is to successively fix the positions of the random walk
through $\mathcal M$ without decreasing the expected number of
distinct vertices visited, conditioned on the positions fixed so far.
To obtain a polynomial-time deterministic algorithm, it thus suffices
to show that $\mathcal M$ can be constructed in polynomial time and
that the conditional expectations can be computed in polynomial time.

\begingroup
\def\theproposition{\arabic{theorem}}
\explorationRunningTime*
\endgroup

\begin{proof}
We may w.l.o.g. assume that the lifetime of $\tg$ is at most $n^2$,
since a simple greedy algorithm yields an exploration in at most
$n^2$ time steps (Lemma~\ref{lem:reachability}), and use this algorithm
whenever the constructed sequence of phases exceeds this bound.
Consequently, $\mathcal M$ has $O(n^2)$ transitions.
Let $K=d(1+32r)$ and let $T=rKm-1$ be the number of transitions
in the first $rK$ phases of $\mathcal M$.
Let $Z=|\{X_0,\ldots,X_T\}|$ be the number of distinct vertices
visited during these phases.
By \Cref{lem:markov-chain}, we have $\bE[Z]\ge n-d$.
We successively fix $X_0=x_0,\ldots,X_T=x_T$, each time choosing
a vertex that maximizes the conditional expectation of $Z$ among
all choices of positive probability.
By the method of conditional expectations, the resulting realization
visits at least $\bE[Z]$ distinct vertices.

To compute the conditional expectation of $Z$ after fixing
$X_0=x_0,\ldots,X_i=x_i$, it suffices to compute, for each vertex
$u$ not yet visited, the probability that $u$ is not visited by
the remaining walk.
This probability can be computed by starting with the distribution
$p$ satisfying $p(x_i)=1$ and successively multiplying $p$ by
$P_{i+1},\ldots,P_T$, setting $p(u)=0$ after each multiplication.
The sum of the entries of the resulting vector gives the desired
probability.
Subtracting the sum of these probabilities from $n$ gives the
conditional expectation of $Z$.

Since every nonzero entry of $P_j$ equals $1/k_j$ with $k_j\le n$
and the number of transitions is polynomially bounded, all intermediate
probabilities have polynomial encoding size.
Thus, the conditional expectations can be computed exactly in
polynomial time.
All remaining steps of the exploration algorithm can likewise be
performed in polynomial time.
\end{proof}

\section*{AI Methodology}
The author independently developed all mathematical results and their
proofs presented in this manuscript.
Afterward, ChatGPT (GPT-6) was used to help check and simplify proofs,
replace redundant arguments with references to known results, edit the
manuscript, and generate TikZ code for figures based on the author's
specifications.
None of these changes affected the asymptotic bounds obtained.
The author verified all mathematical arguments and takes full
responsibility for the manuscript.

\bibliography{main}

\end{document}